\documentclass[final,3p,times,twocolumn]{elsarticle}
\usepackage{amsmath,amssymb,courier}
\usepackage[hidelinks]{hyperref}
\hypersetup{pdftitle={Exploring the Phase Diagram with Lattice QCD},
            pdfauthor={Jana N. Guenther}}
\journal{Journal of Subatomic Particles and Cosmology}
\biboptions{sort&compress}
\newcommand{\mub}{\mu_B}
\newcommand{\hmub}{\hat\mu_B}
\newcommand{\Tpc}{T_{\mathrm{pc}}}

\begin{document}
\begin{frontmatter}
\title{Exploring the Phase Diagram with Lattice QCD}
\author[wuppertal]{Jana N. Guenther}
\ead{jguenther@uni-wuppertal.de}
\affiliation[wuppertal]{organization={Department of Physics, University of Wuppertal},
  addressline={Gau{\ss}stra{\ss}e 20}, city={Wuppertal}, postcode={42119},
  country={Germany}}
\begin{abstract}
The lattice-QCD exploration of the QCD phase diagram has advanced
considerably in recent years through increasingly precise calculations
of thermodynamic observables and fluctuations of conserved charges.
These developments have improved our understanding of strongly
interacting matter at finite temperature and density and provided
new insights into the QCD transition region.

This overview summarizes recent progress in lattice-QCD studies of
the phase diagram, with emphasis on finite-density thermodynamics,
fluctuations and correlations of conserved charges, and deconfinement
observables.
\end{abstract}

\end{frontmatter}

\section{Introduction}

\begin{figure}[!htbp]
\centering
\includegraphics[width=\columnwidth]{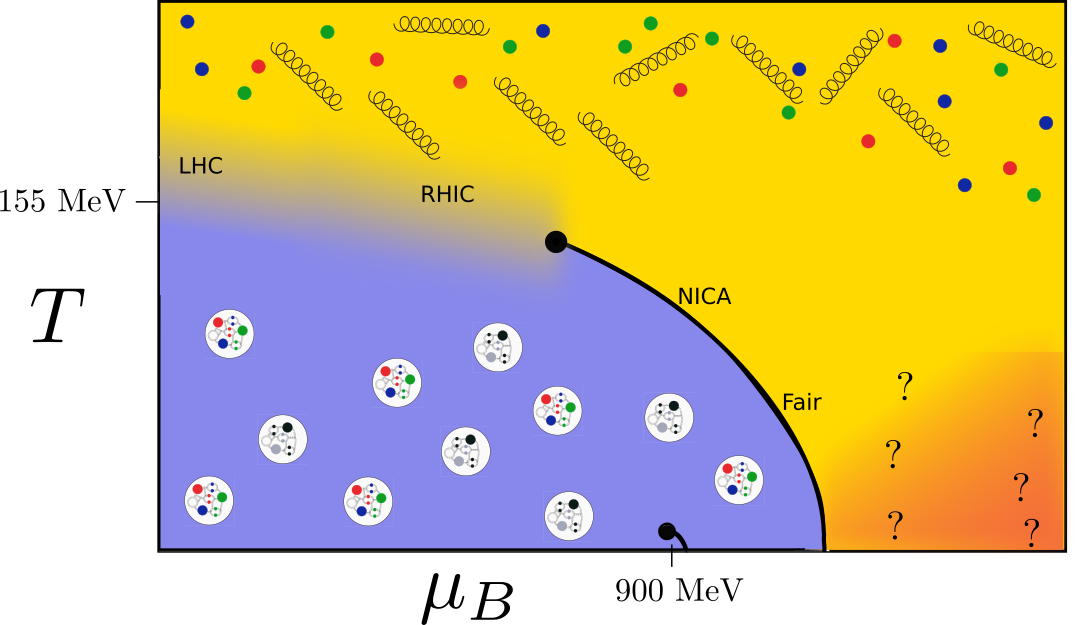}
\caption{Sketch of the QCD phase diagram in the $T$--$\mub$ plane.
The upper black dot and the line extending from it indicate a
hypothetical critical endpoint and first-order transition line.
The locations of the features at finite density are schematic.}
\label{fig:sketch}
\end{figure}

At vanishing baryochemical potential ($\mub=0$), lattice QCD
simulations at physical quark masses show a smooth chiral crossover
around $T=158$~MeV~\cite{Aoki:2006we,Borsanyi:2020fev,HotQCD:2018pds}.
The static quark entropy, obtained from the temperature dependence
of the Polyakov loop, also has a peak in this temperature
range~\cite{Bazavov:2016uvm}. Lattice calculations have traced how
the chiral crossover temperature changes with small real
$\mub$~\cite{Borsanyi:2020fev,HotQCD:2018pds}. Whether the crossover
ends at a critical point and gives way to a first-order transition
at larger $\mub$ remains an open question. Figure~\ref{fig:sketch}
shows how such a first-order line could fit into the QCD phase
diagram.

On the lattice, the temperature is set by the temporal extent
$N_\tau$ and the lattice spacing $a$ through $T=1/(aN_\tau)$.
At fixed temperature, increasing $N_\tau$ allows one to approach
the continuum limit. Near the crossover one also has to control
the light quark masses and the spatial volume. This distinction
matters below, since some results have been extrapolated to the
continuum while others give a first indication of a characteristic
temperature at fixed lattice spacing.

At real $\mub$ the fermion determinant becomes complex,
which prevents standard importance sampling. The methods
discussed below reach different parts of the phase diagram.

\section{The transition from hadrons to the quark--gluon plasma at \texorpdfstring{$\mub=0$}{muB = 0}}
\label{sec:zero}

\begin{figure*}[!t]
\centering
\includegraphics[width=\textwidth]{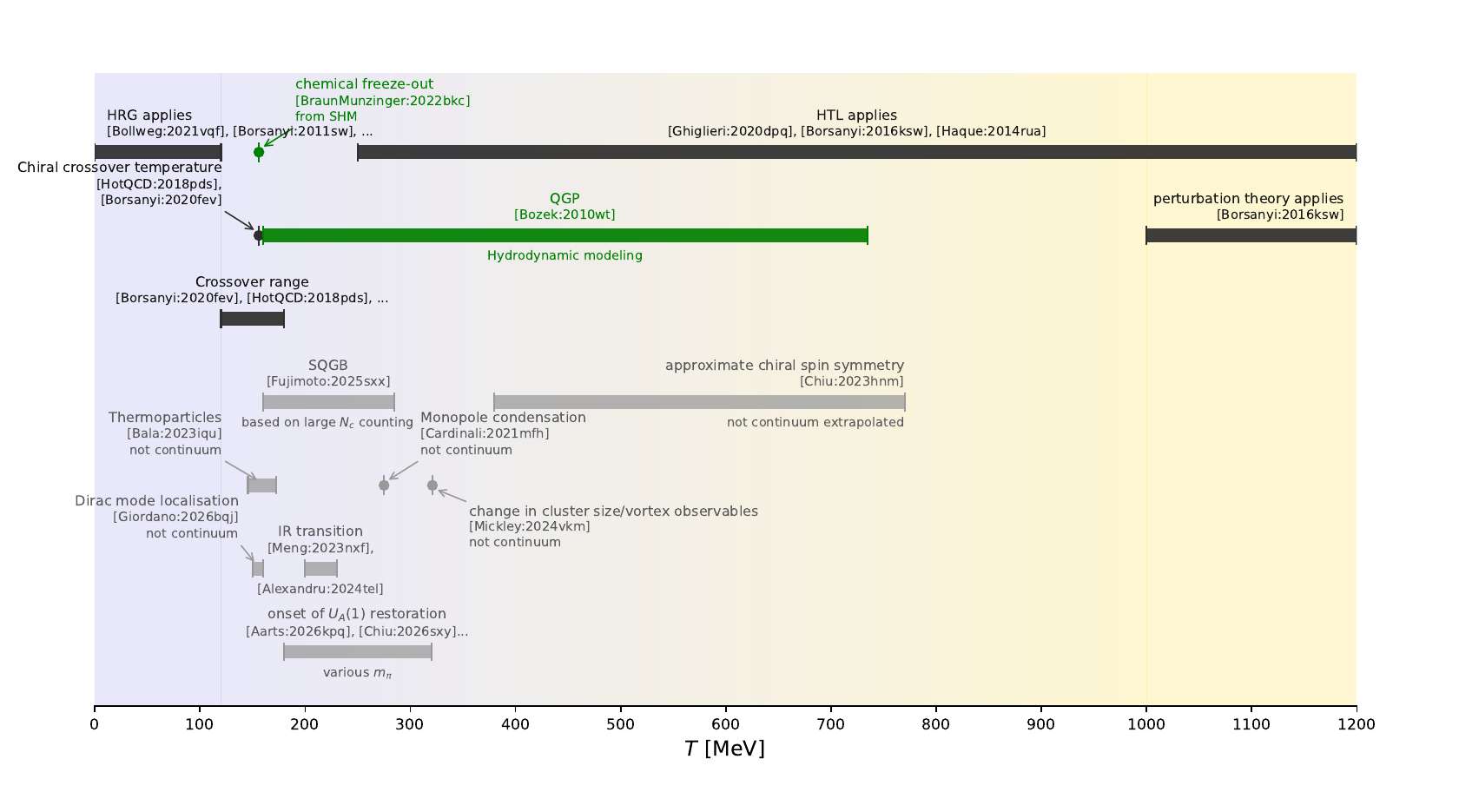}
\caption{Temperature scales associated with the crossover and
deconfinement at $\mub=0$. The upper part shows the chiral crossover
and approximate ranges for the hadron resonance gas (HRG),
hydrodynamic modeling, and weak-coupling descriptions.
The band labeled \emph{Crossover range} illustrates the broad
temperature interval over which the chiral condensate changes
relatively rapidly. The chemical freeze-out point comes from the statistical
hadronization model (SHM). HTL denotes hard thermal loops.
Black denotes established results. Green denotes input from
heavy-ion phenomenology, including chemical freeze-out inferred
from hadron yields and the temperature range probed by
hydrodynamic modeling. The gray entries give temperature scales
or ranges for individual
observables and proposals. The extent of these intervals depends
on the observable and, where applicable, the lattice setup.}
\label{fig:deconfinement}
\end{figure*}

\subsection{What is established?}

At physical quark masses, chiral symmetry is explicitly broken and
the chiral condensate changes rapidly but smoothly with temperature.
Using similar definitions of the chiral pseudocritical temperature,
the HotQCD and Wuppertal--Budapest collaborations obtain consistent
continuum results of $\Tpc=156.5(1.5)$~MeV and $158.0(6)$~MeV,
respectively~\cite{HotQCD:2018pds,Borsanyi:2020fev}.
The range over which the observables change is broader than the
uncertainty on either temperature. Figure~\ref{fig:deconfinement}
shows both a point for the pseudocritical temperature and a band
for the crossover region.

A typical width of the crossover region is of order
$30$~MeV~\cite{Borsanyi:2020fev}.
The numerical value depends on how the width is defined. The
chiral condensate is related to the density of near-zero Dirac
eigenvalues in the chiral limit~\cite{Banks:1980ca}. The
crossover at physical masses and the localization of those
eigenmodes therefore give related, but distinct, information.

With dynamical quarks, center symmetry is explicitly broken.
The Polyakov loop gives access to the free energy $F_Q$ of a
static quark, and the associated entropy $S_Q=-\partial F_Q/\partial T$
peaks close to $\Tpc$~\cite{Bazavov:2016uvm}. The proximity of
these scales is one indication that the chiral and deconfinement
aspects of the crossover are closely related.

The relation between the Polyakov loop and the chiral crossover
can be tested by varying the light quark mass. In $2+1$-flavor
HISQ calculations at $N_\tau=8$, the Polyakov loop and the static
quark free energy showed scaling consistent with an energy-like
observable near the chiral transition~\cite{Clarke:2020htu}.
The scaling analysis explains why a static-quark observable
can also be sensitive to the chiral transition.

Heavy-ion experiments provide complementary information about the same
temperature region.
At small $\mub$, statistical-hadronization fits to hadron yields
in heavy-ion collisions give a chemical freeze-out temperature
close to $\Tpc$~\cite{Andronic:2021shm,Braun-Munzinger:2022bkc,Andronic:2017pug}.
The two temperatures characterize different phenomena.
Chemical freeze-out marks the stage at which hadron abundances
are fixed, while $\Tpc$ characterizes the chiral crossover in
equilibrium. At small $\mub$, the two temperatures are expected
to lie in the same range.

\begin{figure}[!tbp]
\centering
\includegraphics[width=\columnwidth]{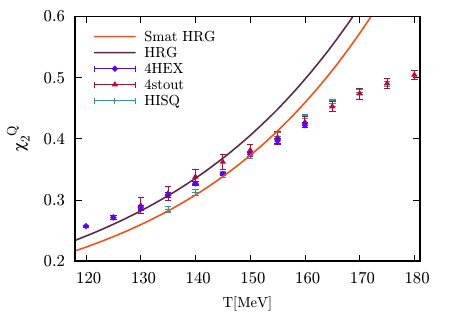}\par\smallskip
\includegraphics[width=\columnwidth]{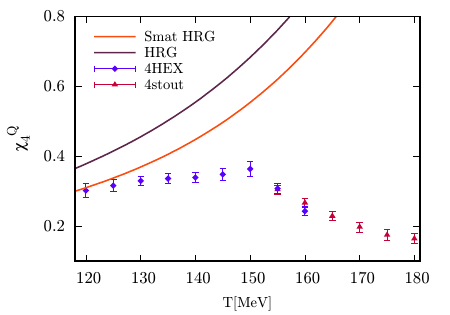}
\caption{Second- and fourth-order electric-charge fluctuations at
vanishing chemical potentials, from Ref.~\cite{Borsanyi:2026jbj}.
The upper panel compares the continuum results for $\chi_2^Q$
obtained with 4HEX, 4stout and HISQ. The lower panel shows the new
continuum $\chi_4^Q$ results and the 4stout comparison. Both panels
show the ideal HRG and the HRG with light-meson interactions
included through an $S$-matrix treatment.}
\label{fig:charge}
\end{figure}

At low temperatures, the hadron resonance gas (HRG) model provides
a good description of lattice QCD thermodynamics. For many
observables, the agreement extends up to temperatures close to
$\Tpc$~\cite{Bollweg:2021vqf,Borsanyi:2011sw}.
Electric-charge fluctuations deviate from the HRG prediction
already below $\Tpc$. Figure~\ref{fig:charge}
shows how these deviations depend on the order of the fluctuation.
The lattice calculation uses $2+1$ flavors with
physical quark masses and the 4HEX staggered action at
$N_\tau=8,10,12,16$. Reducing the taste splittings is particularly
important for electric-charge fluctuations, which receive a
large contribution from charged pions at low $T$.
This study obtained the first continuum result for $\chi_4^Q$
\cite{Borsanyi:2026jbj}.

For both cumulants there are discrepancies with the ideal HRG
below the crossover. The finite-volume effects seen in the
calculation are too small to explain these differences. The
$S$-matrix correction improves the agreement for $\chi_4^Q$,
while it increases the discrepancy in $\chi_2^Q$. This comparison
suggests that the description of the electric-charge sector
of the hadronic phase is still incomplete.

At higher temperatures, resummed perturbation theory describes
selected bulk observables. Comparisons with lattice data at
still higher $T$ provide tests of weak-coupling
thermodynamics~\cite{Ghiglieri:2020dpq,Haque:2014rua,Borsanyi:2016ksw}.
The upper bars in Fig.~\ref{fig:deconfinement} illustrate the
ranges over which the different descriptions have been applied.
The green bar indicates a phenomenological temperature range
for hydrodynamic modeling of the QGP~\cite{Bozek:2010wt,Bozek:2011hbt,Kolb:2003dz,Teaney:2000cw}. Agreement with a bulk
description can coexist with sizable medium effects in
individual channels.

Another way to track changes in the medium across the crossover is
to study screening observables, which also probe the applicability of
perturbation theory at higher temperatures.
Bala et al.~\cite{Bala:2025ilf}
extracted the spatial potential and the spatial string tension
from spatial Wilson-line correlators. In the magnetic sector,
nonperturbative effects remain important up to temperatures of
order $5\Tpc$. Using the lattice potential matched to
dimensionally reduced electrostatic QCD in a two-dimensional
Schr\"odinger equation reproduces the observed splitting between
the vector and pseudoscalar screening masses. The agreement
shows how the long-distance spatial interaction enters a
specific mesonic observable.

\subsection{Tracking particles through the chiral transition}

The change in the relevant degrees of freedom can be seen in
the off-diagonal light-flavor susceptibility $\chi_{11}^{ud}$.
In the hadronic regime, pions carry up and down flavor with
opposite signs and give a negative contribution. The magnitude
of this correlation decreases across the crossover and
approaches zero at higher temperature~\cite{Bellwied:2015lba}.
The change in the relevant degrees of freedom across the crossover
has also been studied in the charm sector using generalized charm
susceptibilities~\cite{Bazavov:2014yba,Kaczmarek:2025dqt}.
To see what happens to particular excitations, one can study
the temperature dependence of their correlators~\cite{Aarts:2015mma,Aarts:2017rrl,Aarts:2014cda,Skullerud:2022yjr}.

In the light--strange and strange--strange pseudoscalar channels,
spatial correlators at $T=145.6$--$172.3$~MeV are consistent with
a low-energy particle-like thermal contribution, referred to as
a thermoparticle~\cite{Bala:2023iqu}. In this analysis the
spectral form inferred from spatial data was tested against
temporal correlators at nonzero momentum. The interval marked
in Fig.~\ref{fig:deconfinement} shows the temperatures covered
by that study. To determine where this description ceases to
hold would require a wider temperature range and control of
the continuum limit.

Similar evidence for a thermal pion contribution above the
crossover was found in two-flavor QCD~\cite{Lowdon:2022xcl}.
For a recent discussion of how these contributions are inferred
from spatial and temporal correlators, see
Ref.~\cite{Philipsen:2025thermal}.

Two recent lattice studies, one of charmonium and one of bottomonium,
use extended operators to suppress continuum contributions and improve
sensitivity to the in-medium peaks. In the charmonium
study, the states below the open-charm threshold remain visible
as quasiparticle peaks over $T=153$--$305$~MeV
\cite{Larsen:2026qvs}. The shifts of the peak positions are small
below $200$~MeV. At the higher temperatures they are of order
$10$~MeV or less for the $1S$ and about $40$--$60$~MeV for the
$1P$ and $2S$ states. In the bottomonium calculation at
$T=133$--$251$~MeV, the shifts are consistent with zero within
the uncertainties, while the thermal widths grow
\cite{Ding:2025fvo}. In both studies the broadening is a more
pronounced effect than the shift of the ground-state peak.

A related question is how the static quark--antiquark potential
changes in the medium. In the analysis of Coulomb-gauge temporal
Wilson-line correlators in Refs.~\cite{Bala:2021fkm,Bazavov:2023dci},
the peak position stays close to the vacuum result over the
distances studied up to about $350$~MeV, while the peak broadens.
A preliminary FASTSUM calculation at $T\approx1.5T_c$ finds
that the inferred thermal modification of the real part
depends on the extraction method~\cite{Skullerud:2026sek}.
Larsen et al.~\cite{Larsen:2026dyq} examine the relation
between the imaginary part of the static potential and
quarkonium widths.
The equilibrium static free energy and the real-time potential
inferred from these correlators are distinct observables.

\subsection{Candidates for additional structure}

The gray entries in Fig.~\ref{fig:deconfinement} show changes
seen with a variety of probes above the crossover. The
temperature obtained from the inflection point of a projected
gauge observable, for example, has a different interpretation
from the onset of degeneracy between two meson correlators.

Center vortices provide one way to study the gauge fields
associated with confinement. In a calculation on anisotropic
FASTSUM ensembles with $m_\pi\approx239$~MeV, projected vortex
clusters continue to percolate above the chiral crossover.
Several geometric observables change around $321(6)$~MeV,
about twice the crossover temperature in that
setup~\cite{Mickley:2024vkm}. Thermal monopoles provide another
probe. The distribution of their wrapping numbers in an
Abelian projection is consistent with condensation at
$T\approx275$~MeV~\cite{Cardinali:2021mfh}. The quoted scales
are for the discretizations studied.

For related studies in pure gauge theories see
Refs.~\cite{Montesi:1998gw,Ramamurti:2018evz,Dehghan:2024blw}. A Bayesian
analysis of jet-quenching measurements also favors a contribution
from chromomagnetic degrees of freedom at $T\approx(1$--$2)\Tpc$
within the model used~\cite{Guo:2025tsf}.

At $T\approx2.6\Tpc$, finite-size scaling of the Dirac
level-spacing statistics on $N_\tau=4$ lattices reveals an
Anderson transition. Low-lying eigenmodes are spatially localized,
while modes above the mobility edge are extended. At the mobility
edge, the spectral statistics change nonanalytically in the
thermodynamic limit. The level statistics and the multifractal
scaling of the eigenmodes are consistent with the three-dimensional
unitary Anderson universality class~\cite{Giordano:2013taa,Ujfalusi:2015nha}.
At $T=230$~MeV, a continuum extrapolation at physical quark masses
gives a nonzero mobility edge~\cite{Bonanno:2023mzj}.

Closer to the chiral crossover, calculations with stout staggered
fermions at physical quark masses place the onset of localization
at $T_{\mathrm{loc}}=155$--$158$~MeV on $N_\tau=8$ lattices.
At $T=165$~MeV, the mobility edge agrees within uncertainties
between $N_\tau=8$ and $10$. A continuum determination of
$T_{\mathrm{loc}}$ remains open~\cite{Giordano:2026bqj}.
Calculations with overlap valence quarks on twisted-mass ensembles
with heavier pions also find a mobility edge. At the lattice
spacings studied, it vanishes below the pseudocritical temperature
of those ensembles~\cite{Kehr:2023wrs}. The onset of localization
provides a microscopic probe of the crossover region. Whether it
leaves a discernible imprint on bulk thermodynamic observables
remains open.

A separate infrared component of the spectrum has been proposed
at higher temperatures. In particular, an infrared peak
separated from the bulk was resolved at $T=230$~MeV at
physical quark masses~\cite{Meng:2023nxf,Alexandru:2024tel}.
Relating this observation to bulk thermodynamics requires
further control of lattice systematics.

Comparisons among meson channels give information about
symmetry restoration. Degeneracy of vector and axial-vector
correlators tests $SU(2)_L\times SU(2)_R$, while
scalar--pseudoscalar and tensor--axial-tensor splittings probe
effective $U(1)_A$ restoration. The axial anomaly breaks
$U(1)_A$ even in the chiral limit, so the disappearance of
chiral splittings need not be accompanied by the disappearance
of axial splittings. The temperature inferred from the latter
depends on the observable, the quark masses and the criterion
used for effective restoration
\cite{Aarts:2026kpq,Bignell:2026ybw,Chiu:2026sxy,Chiu:2024jyz,JLQCD:2024xey,Ward:2024tdm,Ward:2024wze}.
Low Dirac modes provide a complementary probe of the anomaly
\cite{Shanker:2026mtu,Ding:2021dirac}. For a broader discussion
of axial symmetry on the lattice see Ref.~\cite{BorsanyiParotto:2025review}.

Chiral-spin symmetry, $SU(2)_{CS}$, would additionally relate
the axial-vector, tensor and axial-tensor correlators. The
approximate degeneracies have been studied with domain-wall
fermions in spatial and temporal correlators
\cite{Rohrhofer:2017grg,Rohrhofer:2019qwq,Rohrhofer:2019qal,Aoki:2025mue,Chiu:2023hnm,Philipsen:2025thermal}.
These observations have motivated the stringy-fluid
interpretation of an intermediate temperature range
\cite{Glozman:2022lda,Glozman:2022zpy,Philipsen:2022wjj,Glozman:2024hot,Glozman:2024dzz,Glozman:2025twe,Glozman:2025rhe,Cohen:2023hbq,Cohen:2024ffx}.
A related proposal is the spaghetti of quarks with glueballs
(SQGB) regime~\cite{Fujimoto:2025sxx}, motivated by large-$N_c$
arguments. Large-$N_c$ counting has also been used to
distinguish regimes at high density~\cite{McLerran:2007qj}.

\paragraph{Deconfinement across the crossover}
At physical quark masses and $\mub=0$, many bulk observables are
well described by a hadron resonance gas below the crossover.
From about $T\approx140$~MeV onward, the properties of the medium
change gradually. Hadronic excitations acquire thermal widths,
and some heavy-quarkonium states remain identifiable above the
chiral crossover~\cite{Larsen:2026qvs,Ding:2025fvo,Mocsy:2007yj}. Above $T\approx160$~MeV, it is useful to describe
the medium as a quark--gluon plasma. In this temperature range
the plasma is strongly interacting, and medium effects remain
important for some observables up to temperatures of order
$2$--$3\,\Tpc$.

The observables discussed above probe different aspects of this
evolution and identify several characteristic temperatures.
The onset of Dirac-mode localization, for example, marks a
qualitative change in the spectrum within the chiral crossover
region. Taken together, the lattice results support a gradual
change in the relevant degrees of freedom across the crossover.
A separate thermodynamic transition between distinct
high-temperature phases at $\mub=0$ remains to be established.

\section{The QCD phase diagram at \texorpdfstring{$\mub>0$}{muB > 0}}
\label{sec:density}

\subsection{Extrapolations}

At imaginary baryochemical potential, simulations can be performed
with a real positive weight in the setups considered here. One
can then continue the results to real
$\mub$~\cite{deForcrand:2002hgr,Bonati:2015bha,Cea:2015cya,DElia:2016jqh,Bonati:2018nut,Borsanyi:2018grb,Bellwied:2021nrt}. Another approach is to calculate
Taylor coefficients directly at vanishing chemical potentials.
At $\mu_Q=\mu_S=0$, for example, charge conjugation gives
\begin{equation}
\frac{p(T,\mub)-p(T,0)}{T^4}
 = \frac{\chi_2^B(T,0)}{2!}\hmub^2
 + \frac{\chi_4^B(T,0)}{4!}\hmub^4 + \cdots ,
\end{equation}
where $\hmub=\mub/T$. The precision of the higher-order
coefficients and the dependence on the truncation limit the
useful range of the series. The $T'$ expansion exploits the
observation that some thermodynamic observables near the
crossover change with $\mub$ mainly through a shift in their
temperature dependence~\cite{Borsanyi:2021sxv,Borsanyi:2022qlh}.
For example, one can parametrize $\chi_1^B(T,\hmub)/\hmub$ by
$\chi_2^B(T',0)$, with $T'=T[1+\kappa_2(T)\hmub^2+\cdots]$.
The rescaling coefficients can be determined from simulations
at imaginary $\mub$. The range of applicability depends on
the observable and on its temperature dependence.

The $T'$ expansion and an expansion along contours of constant
entropy density were compared with the direct Taylor expansion
using the same high-statistics $16^3\times8$ dataset
\cite{Borsanyi:2026ihm}. At $\mu_Q=\mu_S=0$, the two contour-based
schemes agree through $\mub\approx550$~MeV when susceptibilities
up to eighth order are included. The entropy-based expansion
converges faster in this comparison, with susceptibilities up to
fourth order sufficient to reach about $\mub=500$~MeV.

To follow the crossover to larger baryochemical potentials, one
can look for observables that track the chiral crossover where
its location is known and have smaller finite-volume effects
than the chiral susceptibility. The benchmark is the continuum
chiral crossover line, which has been determined under
strangeness-neutral conditions up to
$\mub\approx300$~MeV~\cite{HotQCD:2018pds,Borsanyi:2020fev}.

In Ref.~\cite{Borsanyi:2025kiv}, this strategy was tested with
two strangeness observables at $n_S=0$ and $\mu_Q=0$: the
strangeness susceptibility $\chi_2^S$ and the ratio
$\mu_S^\star/\mub$. To leading order,
$\mu_S^\star/\mub=-\chi_{11}^{BS}/\chi_2^S$, with the
susceptibilities on the right evaluated at vanishing chemical
potentials. In this calculation, the two observables stayed
close to $0.3$ and $0.25$, respectively, along the chiral
crossover. The contours fixed to their values at $T=158$~MeV
and $\mub=0$ agreed with the chiral line over the range where
they could be compared. The contours also agreed within
uncertainties between the $16^3\times8$ and $24^3\times8$
lattices over the range covered by both volumes.

The continuum-extrapolated contours in that study reached
$\mub\approx400$~MeV at next-to-next-to-leading order. Including
higher orders on the $16^3\times8$ lattice extended the
contours beyond $500$~MeV. On that lattice, the comparison
suggested that the crossover proxy and the chemical freeze-out
curve begin to separate around $\mub=400$--$500$~MeV.

The search for an endpoint requires a probe sensitive to criticality.

\begin{figure}[!tbp]
\centering
\includegraphics[width=\columnwidth]{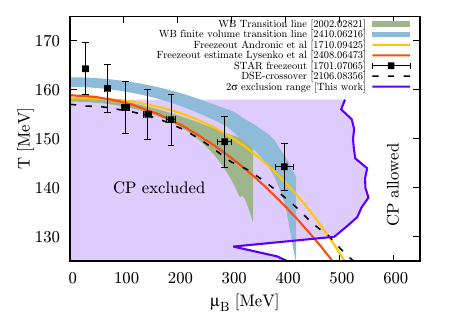}
\caption{Critical-endpoint exclusion region from the
constant-entropy-density analysis of Ref.~\cite{Borsanyi:2025dyp}.
The shaded region is excluded at the $2\sigma$ level within that
analysis. Lattice crossover estimates, a functional-method
result, and chemical freeze-out estimates are shown for
comparison~\cite{Borsanyi:2020fev,Borsanyi:2024xrx,Gunkel:2021oya,Andronic:2017pug,Lysenko:2024hqp,STAR:2017sal}. The label \emph{CP allowed} marks the region in
which the analysis lacks exclusion power at this confidence
level.}
\label{fig:cep}
\end{figure}

One can look for first-order behavior by following contours
of constant entropy density~\cite{Borsanyi:2025dyp}. Let
$T_0$ label a contour by its temperature at $\mub=0$, and
let $T_s(\mub;T_0)$ denote its temperature at nonzero
$\mub$. The contour satisfies
\begin{equation}
 s(T_s(\mub;T_0),\mub)=s(T_0,0).
\end{equation}
For a regular equation of state the contours remain ordered
in $T_0$ at fixed $\mub$. At a critical point the slope of
$T_s$ with respect to $T_0$ can vanish. A first-order jump
in the entropy corresponds to contours coalescing at the
transition temperature. The analytically continued branches
can then develop a negative slope. The slope thus gives a
criterion for testing which regions are compatible with the
onset of first-order behavior.

The analysis combines an improved continuum equation of state
at zero density with continuum-extrapolated results at
imaginary baryochemical potential. The zero-density equation of
state uses $N_\tau=8,10,12,16$,
with the precision around $\Tpc$ improved by about a factor
of two. The entropy densities used for the continuation are
obtained from the zero-density equation of state and the
temperature derivative of the baryon density.

The contours are followed
to real $\mub$ at $n_S=0$ and $\mu_Q=0$. Figure~\ref{fig:cep}
shows the resulting exclusion region. Using a conservative
estimate of the chemical freeze-out curve as a lower bound
on the transition temperature gives
$\mub^{\mathrm{CEP}}\gtrsim450$~MeV at the $2\sigma$
level~\cite{Borsanyi:2025dyp,Lysenko:2024hqp}. The
two-dimensional region shows how this lower bound depends on
the temperature range considered. At larger $\mub$, the
uncertainty in the slope leaves the location of a possible
endpoint open.

\subsection{Canonical ensemble}

In the canonical formulation, the net baryon number $N_B$
is fixed. The main advantage of this approach is that it
gives direct access to finite-density observables and avoids
the systematic uncertainty associated with extrapolation in
$\mub$. At $\mu_Q=\mu_S=0$, the canonical partition
functions are Fourier coefficients of the grand-canonical
partition function at imaginary baryochemical potential,
\begin{equation}
 Z_{N_B}=\int_{-\pi}^{\pi}\frac{d\theta}{2\pi}
          e^{-iN_B\theta}Z_{\rm GC}(T,V,i\theta T).
\end{equation}
The coefficients can be computed by reweighting from
ensembles generated at $\mub=0$. The Fourier projection
involves cancellations that become more severe at higher
baryon number and larger volume. Recent results at physical
quark masses on a $16^3\times8$ lattice follow fixed-density
observables near the crossover out to
$\mub\sim500$~MeV~\cite{Adam:2026rnt}.
This provides a check of the extrapolation methods at the
same volume, lattice spacing and charge constraints.
Larger volumes and additional lattice spacings are needed
to study critical behavior.

\subsection{Density of states}

In the density-of-states approach of Ref.~\cite{Borsanyi:2026mel},
the real part of the Polyakov loop is constrained to sample a wide
range of loop values. The constraint effective potential is expanded
in $\hmub$ at fixed loop value, and the resulting Boltzmann weight
is then integrated over the loop. This resums the pressure expansion
and allows the relative weights of competing minima to change as
$\mub$ increases.

At physical quark masses and a lattice spacing of $a=0.2$~fm,
the sixth-order potential shows a single approximately parabolic
minimum at $T=120$~MeV, a broad minimum at $96$~MeV, and a double
well at $80$~MeV. This pattern is consistent with a crossover
at the highest temperature and a first-order transition at the
lowest, with the intermediate temperature showing the flattening
expected near a critical endpoint. The chemical potentials
associated with these features shift with the truncation order.
A quantitative determination of the endpoint requires control
of the truncation, finite-volume and lattice-spacing effects.

An independent probe of criticality is the search for Lee--Yang zeros
using baryon-number cumulants~\cite{Adam:2025phc}. At $T\approx108$~MeV,
a recent analysis at a single lattice spacing found no unambiguous
signal of a critical endpoint within its sensitivity~\cite{Clarke:2026mmn}.
The poles of the multi-point Pad\'e approximants resembled those
obtained from HRG mock data. A critical endpoint at a lower temperature
remains possible.

\subsection{Complex Langevin}

Complex Langevin simulations evolve gauge fields in the
complexified group using the drift of the complex action.
Gauge cooling controls excursions away from the unitary
manifold. Near zeros of the fermion determinant the drift
can become singular. The distribution of its magnitude
provides a diagnostic for the validity of the method. A
slowly decaying tail can expose problems with the drift even
when the measured observables look stable. The study of
Ref.~\cite{Tsutsui:2025jez} finds a singular-drift limitation
near the crossover, while the method is applicable in much
of the deconfined region.

\begin{figure}[!tbp]
\centering
\includegraphics[width=\columnwidth]{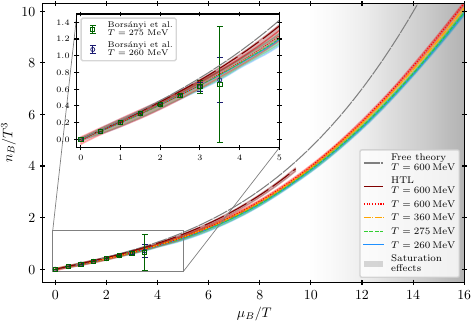}
\caption{Baryon density from complex Langevin simulations at
$T=260$--$600$~MeV, from Ref.~\cite{Mandl:2026ngb}. The inset compares with lattice results
obtained by continuation at small $\mub/T$~\cite{Borsanyi:2022qlh}. The gray shading
indicates the onset of lattice saturation effects.}
\label{fig:cl}
\end{figure}

At higher temperatures, continuum-extrapolated results for the baryon
density in $2+1+1$-flavor QCD at $T=260$--$600$~MeV were obtained
in Ref.~\cite{Mandl:2026ngb}.
The light-quark chemical potentials are varied with the
strange and charm quark chemical potentials set to zero.
Figure~\ref{fig:cl} shows that $n_B/T^3$ depends only weakly
on temperature at fixed $\mub/T$ over the range studied.
In the inset, the result agrees with the lattice continuation
where the two calculations overlap. There is also agreement
with the hard-thermal-loop calculation at small $\mub/T$.
The continuum equation of state reaches $\mub/T$ of about ten.
At sufficiently large $\mub/T$, the finite number of available fermionic
modes on the lattice leads to saturation effects. The
Langevin calculation therefore extends the equation of state
at high temperature, while the canonical and continuation
results address the vicinity of the crossover.

\section{QCD in an external magnetic field}

A background magnetic field lowers the chiral crossover
temperature over the range studied at physical quark
masses~\cite{Bali:2011qj,Bali:2014kia}. It also changes the fluctuations
and correlations of conserved charges. The baryon--electric-charge
correlation $\chi_{11}^{BQ}$ is particularly sensitive to
the field. These susceptibilities also enter the leading
finite-density correction to the pressure under heavy-ion
charge constraints~\cite{Ding:2025jfz,Ding:2025nyh}.

At $\mub=0$, simulations in the asymptotically strong-field limit
give evidence for a first-order thermal transition~\cite{Endrodi:2015oba}.
At physical quark masses, finite-field simulations place the
corresponding critical endpoint between $eB=4$ and
$9~\mathrm{GeV}^2$~\cite{DElia:2021yvk}.

At imaginary baryochemical potential, the Roberge--Weiss
endpoint temperature also decreases with increasing field.
Finite-size scaling on $N_\tau=6$ and $8$ lattices suggests
that the change from a second-order endpoint to a first-order
transition lies between $eB\approx1$ and $2.4~\mathrm{GeV}^2$
\cite{Roberge:1986mm,DElia:2025ybj}. In Ref.~\cite{Borsanyi:2026mag}, the $T'$ expansion was generalized
to dense magnetized matter using a fixed-flux Stefan--Boltzmann
normalization. The resulting pressure, entropy density and interaction
measure have smaller systematic uncertainties from the continuation
than those obtained by standard analytic continuation at fixed
temperature. On the lattice studied, the continuation is
stable up to $\mub/T\approx3$. The quartic coefficient
$\lambda_4$ is compatible with zero, and the dependence of
the quadratic coefficient $\lambda_2$ on the magnetic field
is mild within uncertainties.

\section{Conclusions}

At $\mub=0$, lattice QCD determines the chiral crossover
temperature with good precision. Flavor correlations,
static-quark observables and hadronic correlators change
over different temperature ranges. Understanding how the
additional scales above the crossover are related to one
another and to the bulk thermodynamics remains an open question.

At finite $\mub$, improved extrapolation schemes are extending
the reach of lattice calculations. Strangeness observables trace
the crossover to larger $\mub$, and entropy contours constrain
the location of a possible critical endpoint. Direct calculations
at physical quark masses now probe complementary regions of the
phase diagram. Canonical calculations reach finite densities near
the crossover, while complex Langevin simulations extend the
equation of state at higher temperatures. Where these calculations
overlap with extrapolations, they provide independent checks.

At lower temperatures, density-of-states calculations on finite
lattices show features consistent with a first-order transition
and a critical endpoint. The reach of these methods, and the
possibility of checking them against one another, make the
finite-density phase structure accessible to lattice studies in
regions that were beyond reach only a few years ago.

\section*{Acknowledgments}
I thank the organizers of xQCD 2026 for the invitation and my
collaborators in the Wuppertal--Budapest collaboration.

\renewcommand{\bibfont}{\fontsize{8}{9}\selectfont}
\bibliographystyle{elsarticle-num}
\bibliography{xqcd2026_references}

@article{Aoki:2006we,
  author = {Aoki, Y. and Endr{\H{o}}di, G. and Fodor, Z. and Katz, S. D. and Szab{\'o}, K. K.},
  title = {The order of the quantum chromodynamics transition predicted by the standard model of particle physics},
  journal = {Nature},
  year = {2006},
  volume = {443},
  pages = {675--678},
  doi = {10.1038/nature05120}
}

@article{HotQCD:2018pds,
  author = {Bazavov, A. and others},
  collaboration = {HotQCD},
  title = {Chiral crossover in {QCD} at zero and non-zero chemical potentials},
  journal = {Phys. Lett. B},
  year = {2019},
  volume = {795},
  pages = {15--21},
  doi = {10.1016/j.physletb.2019.05.013}
}

@article{Borsanyi:2020fev,
  author = {Bors{\'a}nyi, S. and others},
  title = {{QCD} crossover at finite chemical potential from lattice simulations},
  journal = {Phys. Rev. Lett.},
  year = {2020},
  volume = {125},
  pages = {052001},
  doi = {10.1103/PhysRevLett.125.052001}
}

@article{Bazavov:2016uvm,
  author = {Bazavov, A. and others},
  collaboration = {TUMQCD},
  title = {Polyakov loop in $2+1$ flavor {QCD} from low to high temperatures},
  journal = {Phys. Rev. D},
  year = {2016},
  volume = {93},
  pages = {114502},
  doi = {10.1103/PhysRevD.93.114502}
}

@article{Borsanyi:2025dyp,
  author = {Bors{\'a}nyi, S. and others},
  title = {Lattice {QCD} constraints on the critical point from an improved precision equation of state},
  journal = {Phys. Rev. D},
  year = {2025},
  volume = {112},
  pages = {L111505},
  doi = {10.1103/rj6r-dmg9}
}

@article{Bellwied:2015lba,
  author = {Bellwied, R. and others},
  title = {Fluctuations and correlations in high temperature {QCD}},
  journal = {Phys. Rev. D},
  year = {2015},
  volume = {92},
  pages = {114505},
  doi = {10.1103/PhysRevD.92.114505}
}

@misc{Borsanyi:2026jbj,
  author = {Bors{\'a}nyi, S. and others},
  title = {Electric charge fluctuations from lattice {QCD} in the continuum limit},
  year = {2026},
  eprint = {2606.14491}
}

@article{Bala:2023iqu,
  author = {Bala, D. and Kaczmarek, O. and Lowdon, P. and Philipsen, O. and Ueding, T.},
  title = {Pseudo-scalar meson spectral properties in the chiral crossover region of {QCD}},
  journal = {JHEP},
  year = {2024},
  volume = {05},
  pages = {332},
  doi = {10.1007/JHEP05(2024)332}
}

@article{Ding:2025fvo,
  author = {Ding, H.-T. and others},
  title = {In-medium bottomonium properties from lattice {NRQCD} calculations with extended meson operators},
  journal = {JHEP},
  year = {2025},
  volume = {05},
  pages = {149},
  doi = {10.1007/JHEP05(2025)149}
}

@misc{Larsen:2026qvs,
  author = {Larsen, R. N. and Petreczky, P. and Dasilva Golan, J. L. and Weber, J. H.},
  title = {Charmonium properties at high temperatures from lattice {QCD}},
  year = {2026},
  eprint = {2605.20034}
}

@article{Bala:2021fkm,
  author = {Bala, D. and others},
  collaboration = {HotQCD},
  title = {Static quark-antiquark interactions at nonzero temperature from lattice {QCD}},
  journal = {Phys. Rev. D},
  year = {2022},
  volume = {105},
  pages = {054513},
  doi = {10.1103/PhysRevD.105.054513}
}

@misc{Bazavov:2023dci,
  author = {Bazavov, A. and others},
  collaboration = {HotQCD},
  title = {Un-screened forces in quark-gluon plasma?},
  year = {2023},
  eprint = {2308.16587}
}

@article{Mickley:2024vkm,
  author = {Mickley, J. A. and Allton, C. and Bignell, R. and Leinweber, D. B.},
  title = {Center vortex evidence for a second finite-temperature {QCD} transition},
  journal = {Phys. Rev. D},
  year = {2025},
  volume = {111},
  pages = {034508},
  doi = {10.1103/PhysRevD.111.034508}
}

@article{Meng:2023nxf,
  author = {Meng, X.-L. and others},
  title = {Separation of infrared and bulk in thermal {QCD}},
  journal = {JHEP},
  year = {2024},
  volume = {12},
  pages = {101},
  doi = {10.1007/JHEP12(2024)101}
}

@article{Alexandru:2024tel,
  author = {Alexandru, A. and Bonanno, C. and D'Elia, M. and Horv{\'a}th, I.},
  title = {Dirac spectral density in $N_f=2+1$ {QCD} at $T=230\,\mathrm{MeV}$},
  journal = {Phys. Rev. D},
  year = {2024},
  volume = {110},
  pages = {074515},
  doi = {10.1103/PhysRevD.110.074515}
}

@article{Giordano:2013taa,
    author = "Giordano, Matteo and Kovacs, Tamas G. and Pittler, Ferenc",
    title = "{Universality and the {QCD} Anderson Transition}",
    doi = "10.1103/PhysRevLett.112.102002",
    journal = "Phys. Rev. Lett.",
    volume = "112",
    number = "10",
    pages = "102002",
    year = "2014"
}

@article{Ujfalusi:2015nha,
    author = "Ujfalusi, Laszlo and Giordano, Matteo and Pittler, Ferenc and Kov{\'a}cs, Tamas G. and Varga, Imre",
    title = "{Anderson transition and multifractals in the spectrum of the Dirac operator of Quantum Chromodynamics at high temperature}",
    doi = "10.1103/PhysRevD.92.094513",
    journal = "Phys. Rev. D",
    volume = "92",
    number = "9",
    pages = "094513",
    year = "2015"
}

@article{Bonanno:2023mzj,
    author = "Bonanno, Claudio and Giordano, Matteo",
    title = "{Continuum limit of the mobility edge and taste-degeneracy effects in high-temperature lattice {QCD} with staggered quarks}",
    doi = "10.1103/PhysRevD.109.054510",
    journal = "Phys. Rev. D",
    volume = "109",
    number = "5",
    pages = "054510",
    year = "2024"
}

@article{Giordano:2026bqj,
    author = "Giordano, Matteo and Kovacs, Tamas G. and Pittler, Ferenc",
    title = "{Dirac mode localization in {QCD} near the crossover temperature}",
    doi = "10.1103/tttq-mvpc",
    journal = "Phys. Rev. D",
    volume = "113",
    number = "11",
    pages = "114514",
    year = "2026"
}

@article{Chiu:2023hnm,
  author = {Chiu, T.-W.},
  title = {Symmetries of meson correlators in high-temperature {QCD} with physical $(u/d,s,c)$ domain-wall quarks},
  journal = {Phys. Rev. D},
  year = {2023},
  volume = {107},
  pages = {114501},
  doi = {10.1103/PhysRevD.107.114501}
}

@article{deForcrand:2002hgr,
  author = {de Forcrand, P. and Philipsen, O.},
  title = {The {QCD} phase diagram for small densities from imaginary chemical potential},
  journal = {Nucl. Phys. B},
  year = {2002},
  volume = {642},
  pages = {290--306},
  eprint = {hep-lat/0205016}
}

@article{Borsanyi:2021sxv,
  author = {Bors{\'a}nyi, S. and others},
  title = {Lattice {QCD} equation of state at finite chemical potential from an alternative expansion scheme},
  journal = {Phys. Rev. Lett.},
  year = {2021},
  volume = {126},
  pages = {232001},
  doi = {10.1103/PhysRevLett.126.232001}
}

@article{Borsanyi:2022qlh,
  author = {Bors{\'a}nyi, S. and others},
  title = {Resummed lattice {QCD} equation of state at finite baryon density: Strangeness neutrality and beyond},
  journal = {Phys. Rev. D},
  year = {2022},
  volume = {105},
  pages = {114504},
  doi = {10.1103/PhysRevD.105.114504}
}

@article{Borsanyi:2025kiv,
  author = {Bors{\'a}nyi, S. and others},
  title = {Finite density {QCD} phase structure from strangeness fluctuations},
  journal = {Phys. Rev. D},
  year = {2026},
  volume = {113},
  pages = {054507},
  doi = {10.1103/kb2f-9f8h}
}

@article{Lysenko:2024hqp,
  author = {Lysenko, A. and Gorenstein, M. I. and Poberezhniuk, R. and Vovchenko, V.},
  title = {Chemical freeze-out curve in heavy-ion collisions and the {QCD} critical point},
  journal = {Phys. Rev. C},
  year = {2025},
  volume = {111},
  pages = {054903},
  doi = {10.1103/PhysRevC.111.054903}
}

@misc{Adam:2026rnt,
  author = {Adam, A. and others},
  title = {Finite density lattice {QCD} without extrapolation: Bulk thermodynamics with physical quark masses from the canonical ensemble},
  year = {2026},
  eprint = {2604.14117}
}

@article{Tsutsui:2025jez,
  author = {Tsutsui, S. and others},
  title = {On the validity of the complex {Langevin} method near the deconfining phase transition in {QCD} at finite density},
  journal = {JHEP},
  year = {2025},
  volume = {10},
  pages = {108},
  doi = {10.1007/JHEP10(2025)108}
}

@article{Mandl:2026ngb,
  author = {Mandl, M. and Sexty, D. and Unterhuber, D.},
  title = {Finite-density equation of state of hot {QCD} using the complex {Langevin} equation},
  journal = {Phys. Rev. D},
  year = {2026},
  volume = {114},
  pages = {L091501},
  doi = {10.1103/31sg-m9sp}
}

@article{Bali:2011qj,
  author = {Bali, G. S. and others},
  title = {The {QCD} phase diagram for external magnetic fields},
  journal = {JHEP},
  year = {2012},
  volume = {02},
  pages = {044},
  doi = {10.1007/JHEP02(2012)044}
}

@article{Ding:2025jfz,
  author = {Ding, H.-T. and Gu, J.-B. and Kumar, A. and Li, S.-T.},
  title = {Second order fluctuations of conserved charges in external magnetic fields},
  year = {2025},
  journal = {Phys. Rev. D},
  volume = {111},
  pages = {114522},
  doi = {10.1103/tgm5-jvyf}
}

@article{Ding:2025nyh,
  author = {Ding, H.-T. and Gu, J.-B. and Kumar, A. and Li, S.-T.},
  title = {Leading-order {QCD} equation of state in strong magnetic fields at nonzero baryon chemical potential},
  journal = {Phys. Rev. D},
  year = {2025},
  volume = {112},
  pages = {094508},
  doi = {10.1103/qpds-94pf}
}

@article{Roberge:1986mm,
  author = {Roberge, A. and Weiss, N.},
  title = {Gauge theories with imaginary chemical potential and the phases of {QCD}},
  journal = {Nucl. Phys. B},
  year = {1986},
  volume = {275},
  pages = {734--745},
  doi = {10.1016/0550-3213(86)90582-1}
}

@article{DElia:2025ybj,
  author = {D'Elia, M. and Maio, L. and Zambello, K. and Zanichelli, G.},
  title = {Roberge--Weiss transition for {QCD} in a magnetic background},
  journal = {Phys. Rev. D},
  year = {2025},
  volume = {111},
  pages = {094509},
  doi = {10.1103/PhysRevD.111.094509}
}

@misc{Borsanyi:2026mag,
  author = {Bors{\'a}nyi, S. and Brandt, B. B. and Endr{\H{o}}di, G. and Guenther, J. N. and Mark{\'o}, G. and Petri, M. A. and Valois, A. D. M.},
  title = {Equation of state of dense magnetized {QCD} matter via a robust analytic continuation},
  year = {2026},
  note = {Accepted for publication in Phys. Rev. D},
  doi = {10.1103/rg5x-h7zx},
  eprint = {2609.05108}
}

@misc{Andronic:2021shm,
  author = {Andronic, A. and Braun-Munzinger, P. and Redlich, K. and Stachel, J.},
  title = {Hadron yields in central nucleus-nucleus collisions, the statistical hadronization model and the {QCD} phase diagram},
  year = {2021},
  eprint = {2101.05747}
}

@article{Bollweg:2021vqf,
  author = {Bollweg, D. and others},
  title = {Second order cumulants of conserved charge fluctuations revisited: Vanishing chemical potentials},
  journal = {Phys. Rev. D},
  year = {2021},
  volume = {104},
  pages = {074512},
  doi = {10.1103/PhysRevD.104.074512}
}

@article{Borsanyi:2011sw,
  author = {Bors{\'a}nyi, S. and others},
  title = {Fluctuations of conserved charges at finite temperature from lattice {QCD}},
  journal = {JHEP},
  year = {2012},
  volume = {01},
  pages = {138},
  doi = {10.1007/JHEP01(2012)138}
}

@article{Ghiglieri:2020dpq,
  author = {Ghiglieri, J. and Kurkela, A. and Strickland, M. and Vuorinen, A.},
  title = {Perturbative thermal {QCD}: Formalism and applications},
  journal = {Phys. Rept.},
  year = {2020},
  volume = {880},
  pages = {1--73},
  doi = {10.1016/j.physrep.2020.07.004}
}

@article{Haque:2014rua,
  author = {Haque, N. and others},
  title = {Three-loop {HTLpt} thermodynamics at finite temperature and chemical potential},
  journal = {JHEP},
  year = {2014},
  volume = {05},
  pages = {027},
  doi = {10.1007/JHEP05(2014)027}
}

@article{Borsanyi:2016ksw,
  author = {Bors{\'a}nyi, S. and others},
  title = {Calculation of the axion mass based on high-temperature lattice quantum chromodynamics},
  journal = {Nature},
  year = {2016},
  volume = {539},
  pages = {69--71},
  doi = {10.1038/nature20115}
}

@misc{Cardinali:2021mfh,
  author = {Cardinali, M. and D'Elia, M. and Pasqui, A.},
  title = {Thermal monopole condensation in {QCD} with physical quark masses},
  year = {2021},
  eprint = {2107.02745}
}

@misc{Aarts:2026kpq,
  author = {Aarts, G. and others},
  title = {On the effective restoration of {$U(1)_A$} symmetry at finite temperature},
  year = {2026},
  eprint = {2604.11916}
}

@misc{Chiu:2026sxy,
  author = {Chiu, T.-W. and Hsieh, T.-H.},
  title = {{RG}-invariant symmetry ratio for {QCD}: A study of {$U(1)_A$} and chiral symmetry restoration},
  year = {2026},
  doi = {10.1103/sngq-mkbh},
  eprint = {2602.14811}
}

@article{Fujimoto:2025sxx,
  author = {Fujimoto, Y. and Fukushima, K. and Hidaka, Y. and McLerran, L.},
  title = {New state of matter between the hadronic phase and the quark-gluon plasma?},
  journal = {Phys. Rev. D},
  year = {2025},
  volume = {112},
  pages = {074006},
  doi = {10.1103/h71y-km92}
}

@misc{Bozek:2011hbt,
  author = {Bo{\.z}ek, P.},
  title = {Spectra, flow and {HBT} in {Pb--Pb} collisions at the {LHC}},
  year = {2011},
  eprint = {1106.5953}
}

@article{Banks:1980ca, author={Banks, T. and Casher, A.}, title={Chiral symmetry breaking in confining theories}, journal={Nucl. Phys. B}, volume={169}, pages={103--125}, year={1980}, doi={10.1016/0550-3213(80)90255-2}}

@article{Clarke:2020htu, author={Clarke, D. A. and others}, title={Sensitivity of the Polyakov loop and related observables to chiral symmetry restoration}, journal={Phys. Rev. D}, volume={103}, pages={L011501}, year={2021}, doi={10.1103/PhysRevD.103.L011501}}

@article{Bala:2025ilf, author={Bala, D. and Kaczmarek, O. and Petreczky, P. and Sharma, S. and Tah, S.}, title={Spatial string tension and its effects on screening correlators in a thermal {QCD} plasma}, journal={Phys. Rev. Lett.}, volume={135}, pages={012301}, year={2025}, doi={10.1103/3tmf-s94w}}

@article{Lowdon:2022xcl, author={Lowdon, P. and Philipsen, O.}, title={Pion spectral properties above the chiral crossover of {QCD}}, journal={JHEP}, volume={10}, pages={161}, year={2022}, doi={10.1007/JHEP10(2022)161}}

@article{Philipsen:2025thermal, author={Philipsen, O.}, title={Emergent chiral spin symmetry, non-perturbative dynamics and thermoparticles in hot {QCD}}, journal={Eur. Phys. J. A}, volume={62}, pages={54}, year={2026}, doi={10.1140/epja/s10050-026-01808-5}}

@article{Bazavov:2014yba,
    author = "Bazavov, A. and others",
    title = "{The melting and abundance of open charm hadrons}",
    doi = "10.1016/j.physletb.2014.08.034",
    journal = "Phys. Lett. B",
    volume = "737",
    pages = "210--215",
    year = "2014"
}

@article{Kaczmarek:2025dqt,
    author = "Kaczmarek, Olaf and Karsch, Frithjof and Petreczky, Peter and Schmidt, Christian and Sharma, Sipaz",
    collaboration = "HotQCD",
    title = "{Generalized susceptibilities and the properties of charm degrees of freedom across the QCD crossover temperature}",
    doi = "10.1103/tz74-d3kh",
    journal = "Phys. Rev. D",
    volume = "112",
    number = "3",
    pages = "034509",
    year = "2025"
}

@article{Skullerud:2026sek,
    author = "Skullerud, Jon-Ivar and others",
    title = "{Heavy Quark Thermodynamics with Anisotropic Lattices}",
    doi = "10.5506/APhysPolBSupp.19.4-A28",
    journal = "Acta Phys. Polon. Supp.",
    volume = "19",
    number = "4",
    pages = "4-A28",
    year = "2026"
}

@misc{Larsen:2026dyq,
    author = "Larsen, Rasmus Normann and Petreczky, Peter and Dasilva Golan, Jorge Luis and Weber, Johannes H.",
    title = "{Complex potential and the thermal width of quarkonium in quark-gluon plasma}",
    eprint = "2610.40220",
    archivePrefix = "arXiv",
    primaryClass = "hep-lat",
    month = "10",
    year = "2026"
}

@misc{Montesi:1998gw, author={Montesi, A. and others}, title={Monopole condensation and color confinement}, year={1998}, eprint={hep-lat/9809036}}

@article{Ramamurti:2018evz, author={Ramamurti, A. and Shuryak, E. and Zahed, I.}, title={Are there monopoles in the quark-gluon plasma?}, journal={Phys. Rev. D}, volume={97}, pages={114028}, year={2018}, doi={10.1103/PhysRevD.97.114028}}

@misc{Dehghan:2024blw, author={Dehghan, Z. and Faber, M.}, title={What do we know about the confinement mechanism?}, year={2024}, eprint={2412.10767}}

@misc{Guo:2025tsf, author={Guo, Y. and Liao, J. and Shi, S.}, title={Bayesian inference of the magnetic component of quark-gluon plasma}, year={2025}, doi={10.1103/svh2-j38f}, eprint={2510.16838}}

@article{Kehr:2023wrs, author={Kehr, R. and Smith, D. and von Smekal, L.}, title={{QCD} Anderson transition with overlap valence quarks on a twisted-mass sea}, journal={Phys. Rev. D}, volume={109}, pages={074512}, year={2024}, doi={10.1103/PhysRevD.109.074512}}

@misc{Bignell:2026ybw, author={Bignell, R. and others}, title={{$U(1)_A$} symmetry restoration at finite temperature with mesonic correlators}, year={2026}, eprint={2601.21178}}

@article{Chiu:2024jyz, author={Chiu, T.-W.}, title={Symmetries of spatial correlators of light and heavy mesons in high temperature lattice {QCD}}, journal={Phys. Rev. D}, volume={110}, pages={014502}, year={2024}, doi={10.1103/PhysRevD.110.014502}}

@misc{JLQCD:2024xey, author={{JLQCD Collaboration}}, title={Axial {U(1)} symmetry near the pseudocritical temperature in {$N_f=2+1$} lattice {QCD} with chiral fermions}, year={2024}, eprint={2401.14022}}

@misc{Ward:2024wze, author={Ward, D. and others}, title={Study of symmetries in finite temperature {$N_f=2$} {QCD} with M\"obius domain wall fermions}, year={2024}, eprint={2412.06574}}

@article{Shanker:2026mtu, author={Shanker, R. and others}, title={Imprints of {$U_A(1)$} chiral anomaly and disorder in the Dirac eigenspectrum of {QCD} at finite temperature}, journal={Phys. Rev. D}, volume={114}, pages={014519}, year={2026}, doi={10.1103/571b-lm3m}}

@article{Ding:2021dirac, author = {Ding, H.-T. and others}, title={Correlated Dirac eigenvalues and axial anomaly in chiral symmetric {QCD}}, journal={Phys. Rev. Lett.}, volume={126}, pages={082001}, year={2021}, doi={10.1103/PhysRevLett.126.082001}}

@misc{BorsanyiParotto:2025review, author={Bors{\'a}nyi, S. and Parotto, P.}, title={The {QCD} phase diagram}, year={2025}, eprint={2512.08843}}

@article{Rohrhofer:2017grg, author={Rohrhofer, C. and others}, title={Approximate degeneracy of {$J=1$} spatial correlators in high temperature {QCD}}, journal={Phys. Rev. D}, volume={96}, pages={094501}, year={2017}, doi={10.1103/PhysRevD.96.094501}}

@article{Rohrhofer:2019qwq, author={Rohrhofer, C. and others}, title={Symmetries of spatial meson correlators in high temperature {QCD}}, journal={Phys. Rev. D}, volume={100}, pages={014502}, year={2019}, doi={10.1103/PhysRevD.100.014502}}

@article{Rohrhofer:2019qal, author={Rohrhofer, C. and others}, title={Chiral-spin symmetry of the meson spectral function above {$T_c$}}, journal={Phys. Lett. B}, volume={802}, pages={135245}, year={2020}, doi={10.1016/j.physletb.2020.135245}}

@article{Aoki:2025mue, author={Aoki, Y. and others}, title={Symmetry of screening masses of mesons in two-flavor lattice {QCD} at high temperatures}, journal={Phys. Rev. D}, volume={111}, pages={114506}, year={2025}, doi={10.1103/yh8j-q93c}}

@misc{Philipsen:2022wjj, author={Philipsen, O. and others}, title={On chiral spin symmetry and the {QCD} phase diagram}, year={2022}, eprint={2211.11628}}

@misc{Glozman:2024hot, author={Glozman, L. Ya.}, title={Chiral spin symmetry and hot {QCD}}, year={2024}, eprint={2402.05852}}

@misc{Glozman:2025rhe, author={Glozman, L. Ya.}, title={On the origin of the {$N_c^1$} scaling in the confined but chirally symmetric phase at high {$T$}}, year={2025}, doi={10.1140/epjc/s10052-025-15080-2}, eprint={2508.05277}}

@article{Cohen:2023hbq, author={Cohen, T. D. and Glozman, L. Ya.}, title={Large {$N_c$} {QCD} phase diagram at {$\mu_B=0$}}, journal={Eur. Phys. J. A}, volume={60}, pages={171}, year={2024}, doi={10.1140/epja/s10050-024-01400-9}}

@misc{Cohen:2024ffx, author={Cohen, T. D. and Glozman, L. Ya.}, title={On interpretation of fluctuations of conserved charges at high {$T$}}, year={2024}, doi={10.1140/epja/s10050-024-01387-3}, eprint={2401.04194}}

@article{McLerran:2007qj, author={McLerran, L. and Pisarski, R. D.}, title={Phases of cold, dense quarks at large {$N_c$}}, journal={Nucl. Phys. A}, volume={796}, pages={83--100}, year={2007}, eprint={0706.2191}}

@misc{Borsanyi:2026ihm,
  author = {Bors{\'a}nyi, Szabolcs and Fodor, Zolt{\'a}n and Guenther, Jana N. and Kumar, Piyush and Parotto, Paolo and P{\'a}sztor, Attila and Wong, Chik Him},
  title = {Expansion schemes for finite density {QCD} equation of state: which one is the best?},
  eprint = {2610.25494},
  archivePrefix = {arXiv},
  primaryClass = {hep-lat},
  year = {2026}
}

@misc{Borsanyi:2026mel,
  author = {Bors{\'a}nyi, Szabolcs and Fodor, Zolt{\'a}n and Guenther, Jana N. and Kumar, Piyush and Parotto, Paolo and P{\'a}sztor, Attila and Peszny{\'a}k, D{\'a}vid and Wong, Chik Him},
  title = {Hints for a {QCD} critical end-point from simulations on a finite lattice},
  eprint = {2611.37783},
  archivePrefix = {arXiv},
  primaryClass = {hep-lat},
  year = {2026}
}

@misc{Braun-Munzinger:2022bkc,
    author = "Braun-Munzinger, Peter and Rustamov, Anar and Stachel, Johanna",
    title = "{{QCD} under extreme conditions}",
    eprint = "2211.08819",
    archivePrefix = "arXiv",
    primaryClass = "hep-ph",
    month = "11",
    year = "2022"
}

@article{Bozek:2010wt,
    author = "Bozek, Piotr and Chojnacki, Mikolaj and Florkowski, Wojciech and Tomasik, Boris",
    title = "{Hydrodynamic predictions for Pb+Pb collisions at $\sqrt{S_{NN}}$ = 2.76 TeV}",
    doi = "10.1016/j.physletb.2010.09.065",
    journal = "Phys. Lett. B",
    volume = "694",
    pages = "238--241",
    year = "2011"
}

@article{Aarts:2014cda,
    author = "Aarts, Gert and Allton, Chris and Harris, Tim and Kim, Seyong and Lombardo, Maria Paola and Ryan, Sin{\'e}ad M. and Skullerud, Jon-Ivar",
    title = "{The bottomonium spectrum at finite temperature from N$_{f}$ = 2 + 1 lattice QCD}",
    doi = "10.1007/JHEP07(2014)097",
    journal = "JHEP",
    volume = "07",
    pages = "097",
    year = "2014"
}

@article{Aarts:2015mma,
    author = {Aarts, Gert and Allton, Chris and Hands, Simon and J{\"a}ger, Benjamin and Praki, Chrisanthi and Skullerud, Jon-Ivar},
    title = "{Nucleons and parity doubling across the deconfinement transition}",
    doi = "10.1103/PhysRevD.92.014503",
    journal = "Phys. Rev. D",
    volume = "92",
    number = "1",
    pages = "014503",
    year = "2015"
}

@article{Aarts:2017rrl,
    author = {Aarts, Gert and Allton, Chris and De Boni, Davide and Hands, Simon and J{\"a}ger, Benjamin and Praki, Chrisanthi and Skullerud, Jon-Ivar},
    title = "{Light baryons below and above the deconfinement transition: medium effects and parity doubling}",
    doi = "10.1007/JHEP06(2017)034",
    journal = "JHEP",
    volume = "06",
    pages = "034",
    year = "2017"
}

@article{Andronic:2017pug,
    author = "Andronic, Anton and Braun-Munzinger, Peter and Redlich, Krzysztof and Stachel, Johanna",
    title = "{Decoding the phase structure of QCD via particle production at high energy}",
    doi = "10.1038/s41586-018-0491-6",
    journal = "Nature",
    volume = "561",
    number = "7723",
    pages = "321--330",
    year = "2018"
}

@article{Bellwied:2021nrt,
    author = "Bellwied, Rene and Borsanyi, Szabolcs and Fodor, Zoltan and Guenther, Jana N. and Katz, Sandor D. and Parotto, Paolo and Pasztor, Attila and Pesznyak, David and Ratti, Claudia and Szabo, Kalman K.",
    title = "{Corrections to the hadron resonance gas from lattice QCD and their effect on fluctuation-ratios at finite density}",
    doi = "10.1103/PhysRevD.104.094508",
    journal = "Phys. Rev. D",
    volume = "104",
    number = "9",
    pages = "094508",
    year = "2021"
}

@article{Bonati:2015bha,
    author = "Bonati, Claudio and D'Elia, Massimo and Mariti, Marco and Mesiti, Michele and Negro, Francesco and Sanfilippo, Francesco",
    title = "{Curvature of the chiral pseudocritical line in QCD: Continuum extrapolated results}",
    doi = "10.1103/PhysRevD.92.054503",
    journal = "Phys. Rev. D",
    volume = "92",
    number = "5",
    pages = "054503",
    year = "2015"
}

@article{Bonati:2018nut,
    author = "Bonati, Claudio and D'Elia, Massimo and Negro, Francesco and Sanfilippo, Francesco and Zambello, Kevin",
    title = "{Curvature of the pseudocritical line in QCD: Taylor expansion matches analytic continuation}",
    doi = "10.1103/PhysRevD.98.054510",
    journal = "Phys. Rev. D",
    volume = "98",
    number = "5",
    pages = "054510",
    year = "2018"
}

@article{Borsanyi:2018grb,
    author = "Borsanyi, Szabolcs and Fodor, Zoltan and Guenther, Jana N. and Katz, Sandor K. and Szabo, Kalman K. and Pasztor, Attila and Portillo, Israel and Ratti, Claudia",
    title = "{Higher order fluctuations and correlations of conserved charges from lattice QCD}",
    doi = "10.1007/JHEP10(2018)205",
    journal = "JHEP",
    volume = "10",
    pages = "205",
    year = "2018"
}

@article{Borsanyi:2024xrx,
    author = "Borsanyi, Szabolcs and Fodor, Zoltan and Guenther, Jana N. and Parotto, Paolo and Pasztor, Attila and Pirelli, Ludovica and Szabo, Kalman K. and Wong, Chik Him",
    title = "{QCD deconfinement transition line up to {\ensuremath{\mu}}B=400{\,}{\,}MeV from finite volume lattice simulations}",
    doi = "10.1103/PhysRevD.110.114507",
    journal = "Phys. Rev. D",
    volume = "110",
    number = "11",
    pages = "114507",
    year = "2024"
}

@article{Cea:2015cya,
    author = "Cea, Paolo and Cosmai, Leonardo and Papa, Alessandro",
    title = "{Critical line of 2+1 flavor QCD: Toward the continuum limit}",
    doi = "10.1103/PhysRevD.93.014507",
    journal = "Phys. Rev. D",
    volume = "93",
    number = "1",
    pages = "014507",
    year = "2016"
}

@article{DElia:2016jqh,
    author = "D'Elia, Massimo and Gagliardi, Giuseppe and Sanfilippo, Francesco",
    title = "{Higher order quark number fluctuations via imaginary chemical potentials in $N_f=2+1$ QCD}",
    doi = "10.1103/PhysRevD.95.094503",
    journal = "Phys. Rev. D",
    volume = "95",
    number = "9",
    pages = "094503",
    year = "2017"
}

@article{Glozman:2022lda,
    author = "Glozman, Leonid Ya. and Philipsen, Owe and Pisarski, Robert D.",
    title = "{Chiral spin symmetry and the QCD phase diagram}",
    doi = "10.1140/epja/s10050-022-00895-4",
    journal = "Eur. Phys. J. A",
    volume = "58",
    number = "12",
    pages = "247",
    year = "2022"
}

@article{Glozman:2022zpy,
    author = "Glozman, L. Ya.",
    title = "{Chiral spin symmetry and hot/dense QCD}",
    doi = "10.1016/j.ppnp.2023.104049",
    journal = "Prog. Part. Nucl. Phys.",
    volume = "131",
    pages = "104049",
    year = "2023"
}

@article{Glozman:2024dzz,
    author = "Glozman, L. Ya. and Nefediev, A. V. and Wagenbrunn, R. F.",
    title = "{Confined but chirally and chiral spin symmetric hot matter}",
    doi = "10.1140/epjc/s10052-025-14164-3",
    journal = "Eur. Phys. J. C",
    volume = "85",
    number = "4",
    pages = "462",
    year = "2025"
}

@misc{Glozman:2025twe,
    author = "Glozman, L. Ya.",
    title = "{Chiral spin symmetry}",
    eprint = "2510.14084",
    archivePrefix = "arXiv",
    primaryClass = "hep-ph",
    month = "10",
    year = "2025"
}

@article{Gunkel:2021oya,
    author = "Gunkel, Pascal J. and Fischer, Christian S.",
    title = "{Locating the critical endpoint of QCD: Mesonic backcoupling effects}",
    doi = "10.1103/PhysRevD.104.054022",
    journal = "Phys. Rev. D",
    volume = "104",
    number = "5",
    pages = "054022",
    year = "2021"
}

@misc{Kolb:2003dz,
    author = "Kolb, Peter F. and Heinz, Ulrich W.",
    editor = "Hwa, Rudolph C. and Wang, Xin-Nian",
    title = "{Hydrodynamic description of ultrarelativistic heavy ion collisions}",
    eprint = "nucl-th/0305084",
    archivePrefix = "arXiv",
    month = "5",
    year = "2003"
}

@article{Mocsy:2007yj,
    author = "Mocsy, Agnes and Petreczky, Peter",
    title = "{Can quarkonia survive deconfinement?}",
    doi = "10.1103/PhysRevD.77.014501",
    journal = "Phys. Rev. D",
    volume = "77",
    pages = "014501",
    year = "2008"
}

@article{STAR:2017sal,
    author = "Adamczyk, L. and others",
    collaboration = "STAR",
    title = "{Bulk Properties of the Medium Produced in Relativistic Heavy-Ion Collisions from the Beam Energy Scan Program}",
    doi = "10.1103/PhysRevC.96.044904",
    journal = "Phys. Rev. C",
    volume = "96",
    number = "4",
    pages = "044904",
    year = "2017"
}

@article{Skullerud:2022yjr,
    author = "Skullerud, Jon-Ivar and others",
    title = "{Hadrons at high temperature: An update from the FASTSUM collaboration}",
    doi = "10.1051/epjconf/202227405011",
    journal = "EPJ Web Conf.",
    volume = "274",
    pages = "05011",
    year = "2022"
}

@article{Teaney:2000cw,
    author = "Teaney, D. and Lauret, J. and Shuryak, Edward V.",
    title = "{Flow at the SPS and RHIC as a quark gluon plasma signature}",
    doi = "10.1103/PhysRevLett.86.4783",
    journal = "Phys. Rev. Lett.",
    volume = "86",
    pages = "4783--4786",
    year = "2001"
}

@article{Ward:2024tdm,
    author = "Ward, David and Aoki, Sinya and Aoki, Yasumichi and Fukaya, Hidenori and Hashimoto, Shoji and Kanamori, Issaku and Kaneko, Takashi and Goswami, Jishnu and Zhang, Yu",
    title = "{Study of Chiral Symmetry and $U(1)_A$ using Spatial Correlators for $N_f$ = 2 + 1 QCD at finite temperature with Domain Wall Fermions}",
    doi = "10.22323/1.453.0182",
    journal = "PoS",
    volume = "LATTICE2023",
    pages = "182",
    year = "2024"
}

@article{Bali:2014kia,
  author = {Bali, G. S. and Bruckmann, F. and Endr{\H{o}}di, G. and Katz, S. D. and Sch{\"a}fer, A.},
  title = {The {QCD} equation of state in background magnetic fields},
  journal = {JHEP},
  volume = {08},
  pages = {177},
  year = {2014},
  doi = {10.1007/JHEP08(2014)177}
}

@article{Endrodi:2015oba,
    author = "Endrodi, Gergely",
    title = "{Critical point in the {QCD} phase diagram for extremely strong background magnetic fields}",
    doi = "10.1007/JHEP07(2015)173",
    journal = "JHEP",
    volume = "07",
    pages = "173",
    year = "2015"
}

@article{DElia:2021yvk,
    author = "D'Elia, Massimo and Maio, Lorenzo and Sanfilippo, Francesco and Stanzione, Alfredo",
    title = "{Phase diagram of {QCD} in a magnetic background}",
    doi = "10.1103/PhysRevD.105.034511",
    journal = "Phys. Rev. D",
    volume = "105",
    number = "3",
    pages = "034511",
    year = "2022"
}

@article{Adam:2025phc,
  author = {Adam, Alexander and Bors{\'a}nyi, Szabolcs and Fodor, Zoltan and
            Guenther, Jana N. and Kumar, Piyush and Parotto, Paolo and
            P{\'a}sztor, Attila and Wong, Chik Him},
  title = {High-precision baryon number cumulants from lattice {QCD} in a
           finite box: Cumulant ratios, {Lee--Yang} zeros, and critical
           endpoint predictions},
  journal = {Phys. Rev. D},
  volume = {113},
  pages = {074525},
  year = {2026},
  doi = {10.1103/pcjv-74sj},
  eprint = {2507.13254},
  archivePrefix = {arXiv},
  primaryClass = {hep-lat}
}

@misc{Clarke:2026mmn,
  author = {Clarke, D. A. and Ding, H.-T. and Gu, J.-B. and Li, S.-T. and
            Mukherjee, Swagato and Petreczky, P. and Schmidt, C. and
            Shu, H.-T. and Ye, K.-F.},
  title = {{QCD} equation of state and search for a critical endpoint at
           {$T=108$ MeV}},
  year = {2026},
  eprint = {2612.03935},
  archivePrefix = {arXiv},
  primaryClass = {hep-lat}
}
\end{document}